\documentclass[a4paper,11pt]{article}
\usepackage{jcap}
\usepackage{amsmath,amssymb}
\usepackage{graphicx}
\usepackage{hyperref}
\usepackage{xcolor}
\usepackage{natbib}
\usepackage{aas_macros}
\usepackage[section]{placeins}
\usepackage{orcidlink}

\newcommand{\NHI}{N_{\rm HI}}
\newcommand{\logNHI}{\log_{10}(N_{\rm HI})}
\newcommand{\dNdX}{{\rm d}N/{\rm d}X}
\newcommand{\zDLA}{z_{\rm DLA}}
\newcommand{\zQSO}{z_{\rm QSO}}
\newcommand{\OMEGA}{\Omega_{\rm DLA}}
\newcommand{\SNRP}{{\rm S/N}_{\rm picca}}

\newcommand{\SNRR}{{\rm S/N}_{\rm red}}
\newcommand{\CDLA}{C_{\rm DLA}}

\usepackage[normalem]{ulem}

\title{\boldmath An updated CNN finder for damped Lyman-$\alpha$ absorbers and its impact on the one-dimensional power spectrum of the DESI Lyman-$\alpha$ forest}

\author[1]{{T.~Tan}\orcidlink{0000-0001-8289-1481},}
\author[1]{{E.~Armengaud}\orcidlink{0000-0001-7600-5148},}
\author[2]{{J.~Chaves-Montero}\orcidlink{0000-0002-9553-4261},}
\author[3,4]{{M.-F.~Ho}\orcidlink{0000-0002-4457-890X},}
\author[5]{{C.~Ravoux}\orcidlink{0000-0002-3500-6635},}
\author[6]{{J.~Aguilar},}
\author[7]{{S.~Ahlen}\orcidlink{0000-0001-6098-7247},}
\author[8]{{F.~Beutler}\orcidlink{0000-0003-0467-5438},}
\author[9,10]{{D.~Bianchi}\orcidlink{0000-0001-9712-0006},}
\author[11]{{D.~Brooks},}
\author[12,13]{{A.~Carnero Rosell}\orcidlink{0000-0003-3044-5150},}
\author[6]{{E.~Chaussidon}\orcidlink{0000-0001-8996-4874},}
\author[6]{{T.~Claybaugh},}
\author[6]{{A.~Cuceu}\orcidlink{0000-0002-2169-0595},}
\author[14]{{A.~de la Macorra}\orcidlink{0000-0002-1769-1640},}
\author[11]{{P.~Doel},}
\author[15,16]{{J.~E.~Forero-Romero}\orcidlink{0000-0002-2890-3725},}
\author[17,18,19]{{E.~Gaztañaga}\orcidlink{0000-0001-9632-0815},}
\author[20]{{Satya~{Gontcho A Gontcho}}\orcidlink{0000-0003-3142-233X},}
\author[21]{{A.~X.~Gonzalez-Morales}\orcidlink{0000-0003-4089-6924},}
\author[22]{{G.~Gutierrez},}
\author[23,24,25,1,26]{{H.~K.~Herrera-Alcantar}\orcidlink{0000-0002-9136-9609},}
\author[24,27,26]{{K.~Honscheid}\orcidlink{0000-0002-6550-2023},}
\author[28]{{M.~Ishak}\orcidlink{0000-0002-6024-466X},}
\author[29]{{R.~Kehoe},}
\author[30]{{D.~Kirkby}\orcidlink{0000-0002-8828-5463},}
\author[6]{{A.~Kremin}\orcidlink{0000-0001-6356-7424},}
\author[6]{{M.~Landriau}\orcidlink{0000-0003-1838-8528},}
\author[31]{{L.~Le~Guillou}\orcidlink{0000-0001-7178-8868},}
\author[32,2]{{M.~Manera}\orcidlink{0000-0003-4962-8934},}
\author[24,25,26]{{P.~Martini}\orcidlink{0000-0002-4279-4182},}
\author[33]{{A.~Meisner}\orcidlink{0000-0002-1125-7384},}
\author[34,2]{{R.~Miquel}\orcidlink{0000-0002-6610-4836},}
\author[35]{{E.~Mueller},}
\author[18]{{S.~Nadathur}\orcidlink{0000-0001-9070-3102},}
\author[36]{{E.~Paillas}\orcidlink{0000-0002-4637-2868},}
\author[1,6]{{N.~Palanque-Delabrouille}\orcidlink{0000-0003-3188-784X},}
\author[37,38,39]{{W.~J.~Percival}\orcidlink{0000-0002-0644-5727},}
\author[40]{{F.~Prada}\orcidlink{0000-0001-7145-8674},}
\author[41]{{I.~P\'erez-R\`afols}\orcidlink{0000-0001-6979-0125},}
\author[42]{{G.~Rossi},}
\author[43]{{E.~Sanchez}\orcidlink{0000-0002-9646-8198},}
\author[44]{{C.~Saulder}\orcidlink{0000-0002-0408-5633},}
\author[6]{{D.~Schlegel},}
\author[19,13]{{M.~Siudek}\orcidlink{0000-0002-2949-2155},}
\author[4]{{G.~Tarl\'{e}}\orcidlink{0000-0003-1704-0781},}
\author[33]{{B.~A.~Weaver},}

\affiliation[1]{IRFU, CEA, Universit\'{e} Paris-Saclay, F-91191 Gif-sur-Yvette, France}
\affiliation[2]{Institut de F\'{i}sica d’Altes Energies (IFAE), The Barcelona Institute of Science and Technology, Edifici Cn, Campus UAB, 08193 Bellaterra (Barcelona), Spain}
\affiliation[3]{Leinweber Center for Theoretical Physics, University of Michigan, 450 Church Street, Ann Arbor, Michigan 48109-1040, USA}
\affiliation[4]{University of Michigan, 500 S. State Street, Ann Arbor, MI 48109, USA}
\affiliation[5]{Universit\'{e} Clermont-Auvergne, CNRS, LPCA, 63000 Clermont-Ferrand, France}
\affiliation[6]{Lawrence Berkeley National Laboratory, 1 Cyclotron Road, Berkeley, CA 94720, USA}
\affiliation[7]{Department of Physics, Boston University, 590 Commonwealth Avenue, Boston, MA 02215 USA}
\affiliation[8]{Institute for Astronomy, University of Edinburgh, Royal Observatory, Blackford Hill, Edinburgh EH9 3HJ, UK}
\affiliation[9]{Dipartimento di Fisica ``Aldo Pontremoli'', Universit\`a degli Studi di Milano, Via Celoria 16, I-20133 Milano, Italy}
\affiliation[10]{INAF-Osservatorio Astronomico di Brera, Via Brera 28, 20122 Milano, Italy}
\affiliation[11]{Department of Physics \& Astronomy, University College London, Gower Street, London, WC1E 6BT, UK}
\affiliation[12]{Departamento de Astrof\'{\i}sica, Universidad de La Laguna (ULL), E-38206, La Laguna, Tenerife, Spain}
\affiliation[13]{Instituto de Astrof\'{\i}sica de Canarias, C/ V\'{\i}a L\'{a}ctea, s/n, E-38205 La Laguna, Tenerife, Spain}
\affiliation[14]{Instituto de F\'{\i}sica, Universidad Nacional Aut\'{o}noma de M\'{e}xico,  Circuito de la Investigaci\'{o}n Cient\'{\i}fica, Ciudad Universitaria, Cd. de M\'{e}xico  C.~P.~04510,  M\'{e}xico}
\affiliation[15]{Departamento de F\'isica, Universidad de los Andes, Cra. 1 No. 18A-10, Edificio Ip, CP 111711, Bogot\'a, Colombia}
\affiliation[16]{Observatorio Astron\'omico, Universidad de los Andes, Cra. 1 No. 18A-10, Edificio H, CP 111711 Bogot\'a, Colombia}
\affiliation[17]{Institut d'Estudis Espacials de Catalunya (IEEC), c/ Esteve Terradas 1, Edifici RDIT, Campus PMT-UPC, 08860 Castelldefels, Spain}
\affiliation[18]{Institute of Cosmology and Gravitation, University of Portsmouth, Dennis Sciama Building, Portsmouth, PO1 3FX, UK}
\affiliation[19]{Institute of Space Sciences, ICE-CSIC, Campus UAB, Carrer de Can Magrans s/n, 08913 Bellaterra, Barcelona, Spain}
\affiliation[20]{University of Virginia, Department of Astronomy, Charlottesville, VA 22904, USA}
\affiliation[21]{Departamento de F\'{\i}sica, DCI-Campus Le\'{o}n, Universidad de Guanajuato, Loma del Bosque 103, Le\'{o}n, Guanajuato C.~P.~37150, M\'{e}xico}
\affiliation[22]{Fermi National Accelerator Laboratory, PO Box 500, Batavia, IL 60510, USA}
\affiliation[23]{Institut d'Astrophysique de Paris. 98 bis boulevard Arago. 75014 Paris, France}
\affiliation[24]{Center for Cosmology and AstroParticle Physics, The Ohio State University, 191 West Woodruff Avenue, Columbus, OH 43210, USA}
\affiliation[25]{Department of Astronomy, The Ohio State University, 4055 McPherson Laboratory, 140 W 18th Avenue, Columbus, OH 43210, USA}
\affiliation[26]{The Ohio State University, Columbus, 43210 OH, USA}
\affiliation[27]{Department of Physics, The Ohio State University, 191 West Woodruff Avenue, Columbus, OH 43210, USA}
\affiliation[28]{Department of Physics, The University of Texas at Dallas, 800 W. Campbell Rd., Richardson, TX 75080, USA}
\affiliation[29]{Department of Physics, Southern Methodist University, 3215 Daniel Avenue, Dallas, TX 75275, USA}
\affiliation[30]{Department of Physics and Astronomy, University of California, Irvine, 92697, USA}
\affiliation[31]{Sorbonne Universit\'{e}, CNRS/IN2P3, Laboratoire de Physique Nucl\'{e}aire et de Hautes Energies (LPNHE), FR-75005 Paris, France}
\affiliation[32]{Departament de F\'{i}sica, Serra H\'{u}nter, Universitat Aut\`{o}noma de Barcelona, 08193 Bellaterra (Barcelona), Spain}
\affiliation[33]{NSF NOIRLab, 950 N. Cherry Ave., Tucson, AZ 85719, USA}
\affiliation[34]{Instituci\'{o} Catalana de Recerca i Estudis Avan\c{c}ats, Passeig de Llu\'{\i}s Companys, 23, 08010 Barcelona, Spain}
\affiliation[35]{Department of Physics and Astronomy, University of Sussex, Brighton BN1 9QH, U.K}
\affiliation[36]{Instituto de Estudios Astrof\'isicos, Facultad de Ingenier\'ia y Ciencias, Universidad Diego Portales, Av. Ej\'ercito Libertador 441, Santiago, Chile}
\affiliation[37]{Department of Physics and Astronomy, University of Waterloo, 200 University Ave W, Waterloo, ON N2L 3G1, Canada}
\affiliation[38]{Perimeter Institute for Theoretical Physics, 31 Caroline St. North, Waterloo, ON N2L 2Y5, Canada}
\affiliation[39]{Waterloo Centre for Astrophysics, University of Waterloo, 200 University Ave W, Waterloo, ON N2L 3G1, Canada}
\affiliation[40]{Instituto de Astrof\'{i}sica de Andaluc\'{i}a (CSIC), Glorieta de la Astronom\'{i}a, s/n, E-18008 Granada, Spain}
\affiliation[41]{Departament de F\'isica, EEBE, Universitat Polit\`ecnica de Catalunya, c/Eduard Maristany 10, 08930 Barcelona, Spain}
\affiliation[42]{Department of Physics and Astronomy, Sejong University, 209 Neungdong-ro, Gwangjin-gu, Seoul 05006, Republic of Korea}
\affiliation[43]{CIEMAT, Avenida Complutense 40, E-28040 Madrid, Spain}
\affiliation[44]{Max Planck Institute for Extraterrestrial Physics, Gie\ss enbachstra\ss e 1, 85748 Garching, Germany}

\emailAdd{ting.tan@cea.fr}

\abstract{We present an update of the convolutional neural network (CNN)
damped Lyman-$\alpha$ absorber (DLA) finder used in the Dark Energy
Spectroscopic Instrument (DESI) Lyman-$\alpha$ (Ly$\alpha$) forest analyses.
The update combines training on DESI DR2 Ly$\alpha$ mock spectra, a GPU-accelerated workflow for the CNN prediction on both simulated and observational spectra, and a
gradient-boosted decision tree that calibrates the
column density of DLA candidates. 
The updated finder improves
purity and completeness relative to the original DESI CNN and
gives consistent performance on independently simulated validation data. It therefore provides a faster, better-calibrated CNN component for upcoming DESI DLA catalogs.
As an application, we study the impact of this updated finder on the one-dimensional Ly$\alpha$ forest power spectrum ($P_{\rm 1D}$). Using an updated DLA mask based on the new finder, we find that the $P_{\rm 1D}$ measured in a mock realization is almost unbiased compared to the $P_{\rm 1D}$ obtained with the truth DLA mask of this mock. Turning to fits on the DESI DR1
$P_{\rm 1D}$ measurements, we find that
the two compressed cosmological parameters ($\Delta^2_\star,n_\star$) remain stable after
the DLA catalog is replaced, while changes are found in the nuisance parameters, reflecting
the different absorber masking.
}

\keywords{damped Ly$\alpha$ systems -- Ly$\alpha$ forest -- one-dimensional power spectrum -- deep learning}

\begin{document}
\maketitle

\section{Introduction}
\label{sec:intro}

The Ly$\alpha$ forest observed in high-redshift quasar spectra is a key
probe of the intergalactic medium (IGM) and the underlying matter
distribution, enabling measurements of baryon acoustic oscillations and
large-scale structure, as well as of small-scale line-of-sight clustering through
the one-dimensional flux power spectrum,
$P_{\rm 1D}$~\citep{McDonald2005,Chabanier2019,ravoux2025desi,DESI.DR2.BAO.lya}.  A physically important subset of the absorption
systems in the same spectra is the population of damped Ly$\alpha$
absorbers (DLAs), conventionally defined by their neutral Hydrogen column density 
$\NHI \geq 2\times10^{20}\,{\rm cm}^{-2}$ and identified through their
broad damping wings~\citep{Wolfe1986,Wolfe2005}.  DLAs dominate the
neutral hydrogen content of the high-redshift Universe and trace the gas
reservoirs associated with galaxy formation over
$2 \lesssim z \lesssim 5$~\citep{Noterdaeme2009,Noterdaeme2012,Prochaska2009,Ho2021,KP6s7-Zou}.  Large DLA samples therefore provide
measurements of the column-density distribution function, the absorber
incidence $\dNdX$, and the cosmic neutral-gas density $\OMEGA$.

For Ly$\alpha$ forest cosmology, DLAs are also
high-column-density contaminants. Their damping wings extend over large wavelength intervals and can bias the reconstructed transmission field when left unmasked, affecting Ly$\alpha$ forest correlations in general. The impact is particularly relevant for broadband and full-shape correlation measurements, whereas measurements of the BAO peak position are less sensitive to these broadband distortions~\citep{FontRiberaMiralda2012,McDonald2005}. In the case of $P_{\rm 1D}$, accurate DLA masking is especially important~\citep{Chabanier2019,
Rogers2018,ravoux2025desi}. $P_{\rm 1D}$ measurements are used to
infer the small scale linear matter power spectrum and the thermal state of the IGM, providing constraints on 
extensions to the standard cosmological model such as massive neutrinos
and warm dark matter~\citep{McDonald2005,Chabanier2019,
PalanqueDelabrouille2020,ravoux2025desi,chaves2026cosmological}. In $P_{\rm 1D}$ analyses, the impact of DLAs is mitigated both at the measurement stage, by masking the forest data based on a DLA catalog, and at the interpretation stage, by including a residual 
contamination model into the likelihood. Both under-masking and over-masking of DLAs at the catalog level have a non-negligible impact on the $P_{\rm 1D}$ measurement, so
accurate automated DLA detection is important for controlling these effects.

The Dark Energy Spectroscopic Instrument
(DESI~\textcolor{blue}{\cite{DESI2016b.Instr,DESI2022.KP1.Instr}}) is a spectroscopic instrument on the Mayall
4-m Telescope at Kitt Peak National Observatory that combines a
wide-field optical corrector, a robotic fiber-positioning system, and
ten three-arm spectrographs to obtain spectra for thousands of targets
per exposure~\textcolor{blue}{\citep{Corrector.Miller.2023,FiberSystem.Poppett.2024}}.
The spectra are processed by the DESI spectroscopic
pipeline~\textcolor{blue}{\citep{Spectro.Pipeline.Guy.2023}}, and the survey execution is
described in \textcolor{blue}{\cite{SurveyOps.Schlafly.2023}}. DESI Data Release 1
(DR1) provides the first-year main-survey spectra together with
reprocessed Survey Validation data~\textcolor{blue}{\citep{DESI2024.I.DR1}}, while DR2 extends the sample to the first three years of the survey. The work presented here concentrates on both DESI DR1 and DR2
data releases, which already were used for a range of cosmological measurements~\textcolor{blue}{\citep{DESI2024.VII.KP7B,DESI.DR2.DR2,DESI.DR2.BAO.lya}}.

For the DESI DR1 Ly$\alpha$ BAO analysis~\textcolor{blue}{\cite{DESI2024.IV.KP6}}, DLA contamination was
mitigated using a DLA catalog built from two automated finders:
a convolutional neural network (CNN) retrained for DESI by
\cite{Wang2022}, based on the architecture of \cite{Parks2018}, and a
Gaussian-process (GP) catalog implementation of \cite{Ho2021}.  The DR1 DLA catalog
construction and the corresponding statistical DLA analysis are
presented in \textcolor{blue}{\cite{KP6s7-Zou}}.  For subsequent DESI Ly$\alpha$
forest analyses, \textcolor{blue}{\cite{Y3.lya-s2.Brodzeller.2025}} introduced the DLA Toolkit, a
template-fitting finder: DR2 Ly$\alpha$ analyses rely on a combination of the CNN, GP,
and template-based DLA catalogs, which is also described in~\textcolor{blue}{\cite{Y3.lya-s2.Brodzeller.2025}}.

The CNN model used up to now was trained on early DESI
mocks.  When evaluated on more realistic, high-statistics DESI DR2 mock
samples, the original CNN shows reduced completeness, particularly at
low signal-to-noise ratio S/N, and near the DLA column-density threshold. It also exhibits a
systematic underestimation of $\NHI$~\textcolor{blue}{\citep{Y3.lya-s2.Brodzeller.2025}}.  These
limitations motivate improvements to the CNN algorithm, in particular retraining it on DR2 mock spectra and reassessing
its catalog-level performance.

In this paper we present an updated CNN DLA finder designed for the analysis of
DESI data. We train and validate the finder on DR2 mock
spectra, and build new CNN-based DLA catalogs based on DESI DR1 and DR2 samples. The work carried out to update the finder has three components. First, we
retrain the CNN on DR2 mock spectra using separate models for
different S/N regimes.  Second, we calibrate the CNN column-density
estimate with a gradient-boosted decision tree applied to the candidate catalog.  Third, we refactor the CNN prediction
pipeline into a GPU-accelerated workflow for both mock and
observational spectra.  We validate the updated finder on two different mock realizations.
As a first application, we then study the impact of this new finder on the DESI DR1 $P_{\rm 1D}$ analysis, both at the measurement and cosmological interpretation levels.

The paper is organized as follows.  Section~\ref{sec:data} describes
the DESI Ly$\alpha$ sample and the mock spectra used for training and
validation.  Section~\ref{sec:method} presents the CNN retraining and prediction pipeline, as well as the new $\NHI$ calibration. Section~\ref{sec:performance}
quantifies the finder performance on mock catalogs.  Section~\ref{sec:p1d}
tests the impact of the updated catalog on the one-dimensional
Ly$\alpha$ forest power spectrum and on the corresponding likelihood
fit.  We summarize our conclusions in Section~\ref{sec:discussion}.

\section{Data samples}
\label{sec:data}
In this work, we use DESI DR2 mock spectra to train and validate the updated DLA finder. We also apply the updated finder to DESI DR1 and DR2 observational spectra. We use the updated DR1 DLA catalog for the  $P_{\rm 1D}$ measurement and analysis carried out in Section~\ref{sec:p1d}. The updated DR2 DLA catalog will be published as part of a DR2 value-added catalog (VAC).

\subsection{DESI quasar spectra}
\label{subsec:dr1_sample}
DESI DR1 data~\textcolor{blue}{\citep{DESI2024.I.DR1}} comprise the first year of
DESI main-survey spectroscopy, together with a uniform reprocessing of
the Survey Validation observations released previously with the DESI
Early Data Release. The quasar catalog used in this study is constructed by combining the \texttt{redrock}\footnote{\url{https://github.com/desihub/redrock}}
template-fitting pipeline, QuasarNET, and an Mg\,\textsc{II} afterburner, which together provide quasar classification and redshift measurements~\textcolor{blue}{\citep{QSO.TS.Chaussidon.2023,DESI2024.I.DR1}}. The redshift corrections
described by \textcolor{blue}{\cite{KP6s4-Bault}} are also applied. 

Broad absorption line (BAL) quasars are identified using the DESI BAL catalog construction described by \textcolor{blue}{\cite{2023arXiv230903434F}}. Based on this BAL catalog, we flag regions where broad quasar-intrinsic absorption can overlap with, or be confused with, intervening DLA absorption.

\subsection{DLA catalogs and masks}
\label{subsec:dla_catalogs}

In this study we make use of the following DLA finders and their associated catalogs in DESI: W22 denotes the original DESI CNN finder
of \cite{Wang2022}, based on the architecture of \cite{Parks2018}. The corresponding DESI DR1 DLA catalog and associated statistical DLA analysis are presented in \textcolor{blue}{\cite{KP6s7-Zou}}.
Ho21 denotes the Gaussian-process DLA catalog implementation of
\cite{Ho2021}.  B25 denotes the template-fitting DLA Toolkit of
\textcolor{blue}{\cite{Y3.lya-s2.Brodzeller.2025}}. \textcolor{blue}{\cite{Y3.lya-s2.Brodzeller.2025}} also presents the combined DLA catalog used for the DESI DR2 BAO measurement.

DLA catalogs and masks are built from the finder's outputs, usually by setting cuts on their infered column density $N_{\rm HI}$, and on some ``confidence'' number specific to the finder's algorithm. Since the finder's efficiency depends on the level of noise present in the original spectra, those cuts may be set as a function of S/N. For the CNN catalogs, we denote the DLA confidence score by $Conf_{DLA}$, with the corresponding catalog field denoted \texttt{DLA\_CONFIDENCE}. Unless stated otherwise, we use
this notation for both W22 and the updated CNN presented in this work. For Ho21 the DLA confidence is defined as $P_{\rm DLA}$, and the figure of merit in the template-fitting method of B25 is called $\Delta \chi^2_r$.

\begin{table}[t]
\centering
\caption{Summary of some DLA-catalog operating points used in DESI Ly$\alpha$ analyses. W22 denotes the original DESI CNN finder \cite{Wang2022}; the updated CNN refers to the finder presented in this work; Ho21 refers to~\cite{Ho2021}; B25 refers to the template-fitting finder in~\textcolor{blue}{\cite{Y3.lya-s2.Brodzeller.2025}}. For~\textcolor{blue}{\cite{DESI2024.IV.KP6}}, the noise-related cut is S/N$>3$ where the S/N is measured in the Ly$\alpha$ forest spectral region, while~\textcolor{blue}{\cite{DESI.DR2.BAO.lya}} uses S/N$>2$ where the S/N is measured in the spectral region redward of the quasar's Ly$\alpha$ emission line. In addition, all cuts also include the high-column density selection $\log_{10}N_\mathrm{HI}>20.3$.}
\label{tab:dla_operating_points}
\renewcommand{\arraystretch}{1.35}
\begin{tabular}{l l l l}
\hline\hline
Catalog
  & $C_\mathrm{DLA}$ (W22/updated CNN)
  & $P_\mathrm{DLA}$ (Ho21)
  & $\Delta\chi^2_r$ (B25) \\
\hline
DR1 BAO \textcolor{blue}{\cite{DESI2024.IV.KP6}}
  & $>0.5$
  & $>0.5$
  & --- \\
DR2 BAO \textcolor{blue}{\cite{DESI.DR2.BAO.lya}}
  & $>0.6$
  & $>0.99$
  & $>0.03$ \\
DR1 P1D \cite{ravoux2025desi}
  & $>0.2$ (S/N${}>3$),\; 
  & $>0.9$
  & --- \\
  & $>0.3$ (S/N${}<3$) &  & \\
DR1 P1D (this work, Sec.~\ref{sec:p1d})
  & $>0.05$
  & ---
  & --- \\
\hline\hline
\end{tabular}
\end{table}

Different DESI Ly$\alpha$ analyses have been using different sets of cuts based on the finder's outputs: Table~\ref{tab:dla_operating_points} summarizes the cut choices made for some of them.





\subsection{Simulated spectra}
\label{subsec:mocks}

In this work, we use two independent sets of synthetic DESI quasar spectra, that are part of mocks developed for the DESI DR2 analyses: LyaCoLoRe and Saclay. For each
suite, we used a single realization labeled \texttt{mock0}, referred to below
as LyaCoLoRe mock0 and Saclay mock0, respectively.

\begin{itemize}
    \item \textbf{LyaCoLoRe mock.} LyaCoLoRe~\citep{FarrLyaCoLoRe2020,RamirezPerez2022} models the intergalactic medium using a fluctuating Gunn--Peterson approximation applied to a log-normal matter density field. Quasar positions are drawn by Poisson sampling of the simulated density field. Transmitted-flux skewers are then constructed for each sightline.
    \item \textbf{Saclay mock.} The \texttt{SaclayMocks} package~\citep{Etourneau2024} generates transmitted-flux skewers in a similar way, but with different implementation prescriptions for the Ly$\alpha$ forest redshift-space distortions, and for quasar position drawing.
\end{itemize}

In both cases, transmitted-flux skewers are postprocessed with the \texttt{quickquasars} script from
\texttt{desisim}\footnote{\url{https://github.com/desihub/desisim}} to
add a quasar continuum template~\citep{McGreer2021}, instrumental
noise~\citep{Kirkby2016}, and absorption from intergalactic metal lines,
BAL features, and DLAs. The truth DLA information (individual DLA positions in the spectra, and their column densities) are therefore known, and can be used both for training and
validation of the updated CNN finder. The DLA redshift and column-density distributions in these mocks
follow the model implemented in
\texttt{pyigm}\footnote{\url{https://github.com/pyigm/pyigm}}.

These two mocks therefore use independent mock-generation
implementations. In this work, we use the LyaCoLoRe mock0 both as the CNN training sample and the
primary validation sample. The Saclay mock0 provides an independent
test
of performance across mock-generation methods.

These DR2 mocks provide a more realistic spectral configuration than the mock sample originally used in~\cite{Wang2022}.

\section{Method}
\label{sec:method}

The updated finder builds on the DESI CNN DLA algorithm of W22,
itself adapted from the multi-task architecture of \cite{Parks2018}.  We
retrain the model on LyaCoLoRe
mock0 in three S/N subsamples, implement
a unified GPU-accelerated prediction workflow for mock and observational
spectra, and calibrate the reported column densities with a
gradient-boosted decision tree. 

\begin{figure}[htbp]
\centering
\includegraphics[width=\textwidth]{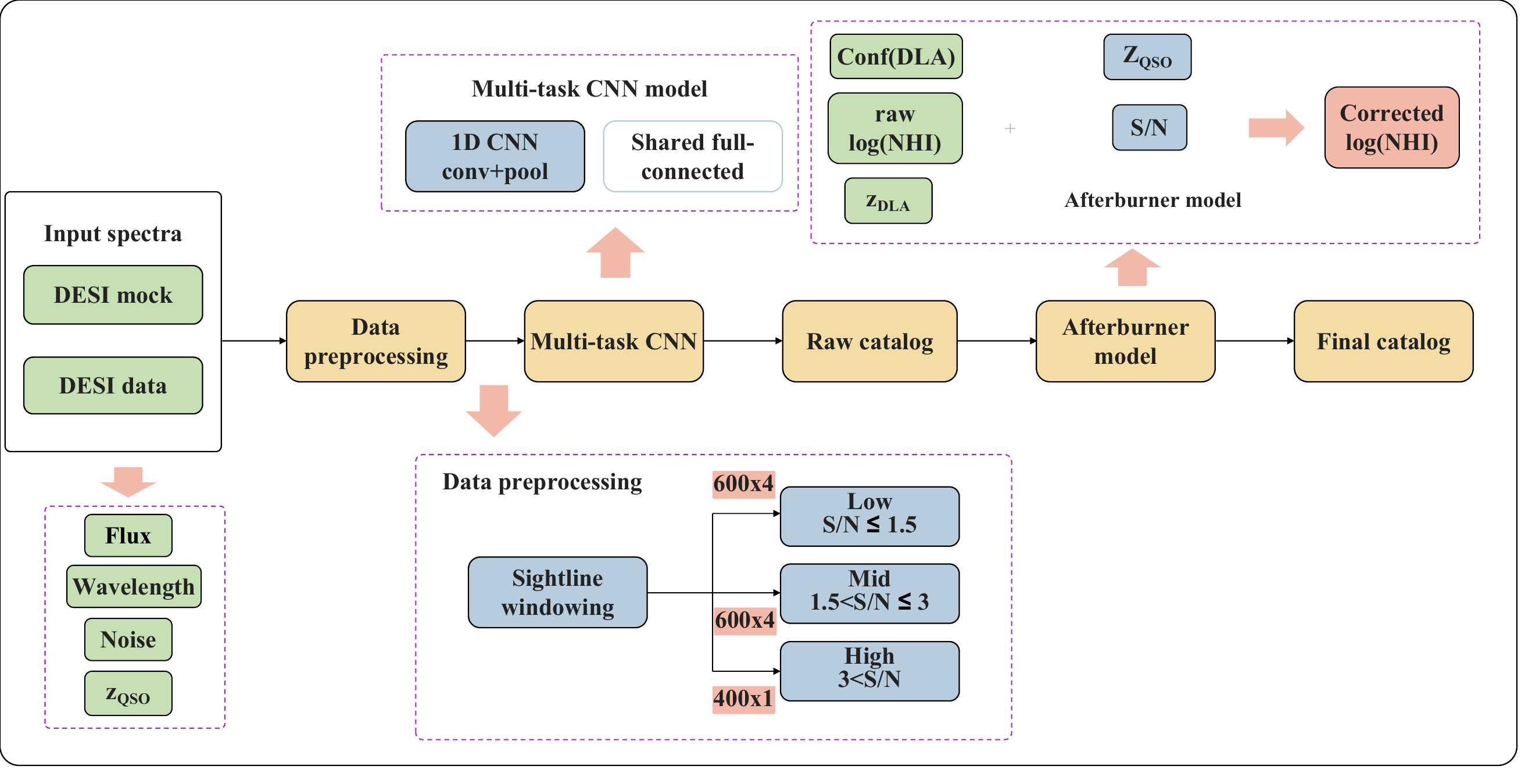}
\caption{Architecture of the updated CNN DLA finder.
Spectra are converted into sliding windows and assigned to one of three
independently trained CNNs according to their S/N.  The input dimensions
give the number of pixels and channels: $600\times4$ denotes a
600-pixel window containing the original flux and three median-smoothed
versions with filter widths of 3, 7, and 15 pixels.  All four channels
retain the same 600-pixel grid.  The $400\times1$ input contains the
original flux in a 400-pixel window.  In each CNN, ``conv + pool''
denotes convolution and max pooling, and ``shared FC'' denotes a fully
connected layer whose output feeds the three prediction branches.
The multi-task CNN jointly predicts DLA classification, absorber
position, and raw column density.  These outputs yield the catalog
confidence score $Conf_{DLA}$, $\zDLA$, and raw $\logNHI$.}
\label{fig:architecture}
\end{figure}

\subsection{CNN DLA model}
\label{subsec:cnn_arch}

The W22 architecture applies three convolutional layers, each followed
by max pooling, to a sliding spectral window~\citep{Wang2022}.  A fully
connected layer combines the extracted features and passes the same
representation to three separate branches for DLA classification,
absorber position, and column density.  Each branch consists of a fully
connected layer that produces a scalar output.  We retain this architecture in
the updated finder, shown in Figure~\ref{fig:architecture}.  The
window-level predictions are combined into catalog estimates of
$Conf_{DLA}$, $\zDLA$, and raw $\logNHI$.

The updated finder is based on three different CNNs, adapted to three data signal-to-noise $\SNRP$ bins, where $\SNRP$ is measured in the Ly$\alpha$ forest region of each spectrum, by the Ly$\alpha$ analysis package
\texttt{picca} \footnote{https://github.com/igmhub/picca}. These three independent CNN models correspond to
\begin{equation}
  0 \leq \SNRP < 1.5, \qquad
  1.5 \leq \SNRP < 3, \qquad
  \SNRP \geq 3.
\end{equation}
Following the low-S/N preprocessing of W22, the two lower-S/N models
use a four-channel representation of each
sightline window: the original flux and three median-smoothed versions
with smoothing widths of 3, 7, and 15 pixels.  These windows are
600 pixels long.  The high-S/N model uses the original single-channel
raw-flux representation with a 400-pixel window.  These choices keep the
high-S/N input close to the previous CNN finder, while giving the
lower-S/N models explicit access to broad absorption features that are
otherwise difficult to distinguish from pixel noise. As a technical point, for the two models with $\SNRP < 3$, the column-density branch internally uses the
shifted regression target
\begin{equation}
  y_{\NHI} = \logNHI - 20.5 ,
  \label{eq:nhi_shift}
\end{equation}
This rescaling keeps the numerical values
of the lower-S/N regression targets close to unity over the DLA range.
The high-S/N model instead uses the unshifted $\logNHI$ target. This method is performed in practice to reduce the numerical uncertainty in $\logNHI$ estimation.

The LyaCoLoRe mock0 sample (section~\ref{subsec:mocks}) contains
796,960 sightlines with non-negative $\SNRP$: 312,761, 187,175, and
297,024 in the low-, intermediate-, and high-S/N bins, respectively. Within each sightline, we randomly select equal numbers of truth DLA (``positive'' windows) around truth absorbers with $\logNHI>19.3$ and DLA-free spectral regions (``negative'' windows). This selection retains 190,979 sightlines
(69,792, 46,078, and 75,109 in the low-, intermediate-, and high-S/N
bins, respectively). We randomly hold out 20\% of the resulting
data files for internal validation, keeping all sampled windows
from each sightline together. Both training and validation thus
contain positive and negative windows.


Relative to W22, the loss function includes focal loss~\citep{Lin2017Focal} for classification, separately weighted regression losses, and the above-mentioned shifted column-density target for the two lower-S/N models.  We also use learning-rate warm-up followed by cosine decay and gradient clipping. For each window $i$, the truth catalog defines a classification label:
$c_i=1$ identifies a positive window whose center lies in the labeled
region around a truth DLA, and $c_i=0$ identifies a negative window
whose center lies in the surrounding forest background.  Border regions
around the DLA and regions near its corresponding Ly$\beta$ absorption
are excluded when constructing these labels.  This selection follows
the W22 treatment of ambiguous boundaries and associated Ly$\beta$
features.  The position-offset and column-density
branches are masked by $c_i$, so they contribute to the loss functions $L_z$ and $L_{\NHI}$ for
positive DLA windows. Explicitly:

\begin{align}
  L_z &=
  \frac{\sum_{i=1}^{B} c_i\,(\widehat{\Delta x}_i-\Delta x_i)^2}
       {\sum_i c_i + \epsilon},\\
  L_{\NHI} &=
  \frac{\sum_{i=1}^{B} c_i\,(\widehat{\logNHI}_i-\logNHI_i)^2}
       {\sum_i c_i + \epsilon}.
\end{align}
Here $B$ is the number of windows in a mini-batch, and hats denote CNN
predictions of the truth targets. The position target $\Delta x_i$ is
the signed displacement in pixels from the window center to the truth
DLA center; $L_z$ is the corresponding localization loss. The
column-density target is $\logNHI_i$. For the two lower-S/N models,
shifting both this target and its prediction by 20.5 as in
eq.~(\ref{eq:nhi_shift}) leaves their difference unchanged.
We set $\epsilon=10^{-6}$ to avoid division by zero in mini-batches
without positive windows.

For classification, we use the $\alpha$-balanced focal loss of
\cite{Lin2017Focal}, averaged over both positive and negative windows:
\begin{equation}
  L_{\rm cls} =
  -\frac{1}{B}\sum_{i=1}^{B}
  \alpha_{t,i}(1-p_{t,i})^\gamma \log p_{t,i}.
\end{equation}
Here $p_i$ is the sigmoid classification output for window $i$,
interpreted as its positive-class probability and distinct from the
catalog confidence $Conf_{DLA}$. For $c_i=1$, $p_{t,i}=p_i$ and
$\alpha_{t,i}=\alpha$; for $c_i=0$, $p_{t,i}=1-p_i$ and
$\alpha_{t,i}=1-\alpha$. The parameter $\alpha$ weights the two classes,
while $\gamma\geq0$ controls the downweighting of well-classified windows.
The global scalar
objective minimized by Adam~\citep{Kingma2014} takes the form
\begin{equation}
  L =
  \lambda_{\rm cls}L_{\rm cls}
  + \lambda_z L_z
  + \lambda_{\NHI}L_{\NHI}.
\end{equation}
The coefficients $\lambda_{\rm cls}$, $\lambda_z$, and
$\lambda_{\NHI}$ set the relative weights of the classification,
position-offset, and column-density losses, respectively.
This form separates the detection problem from the absorber-property
regressions and restricts position-offset and column-density training to
positive DLA windows.

The final checkpoints use $\gamma=2.0$ in all three S/N regimes.  For
the high-S/N model we use $\alpha=0.25$, the default task weights
$(\lambda_{\rm cls},\lambda_z,\lambda_{\NHI})=(1,1,1)$, an initial
learning rate of $5\times10^{-5}$, and 300,000 training iterations.  For
the two lower-S/N models we use $\alpha=0.5$,
$(\lambda_{\rm cls},\lambda_z,\lambda_{\NHI})=(1,0.1,5)$, an initial
learning rate of $10^{-5}$, and the shifted target in
eq.~(\ref{eq:nhi_shift}).  The lower-S/N checkpoints are trained for
200,000 iterations in the $\SNRP<1.5$ bin and 500,000 iterations in the
$1.5\leq\SNRP<3$ bin.  All three trainings use Adam with a 20,000-step
linear warm-up, cosine learning-rate decay to 10\% of the initial value,
and gradient clipping at global norm 5.0.  The increased
$\lambda_{\NHI}$ and reduced $\lambda_z$ in the two lower-S/N models were
chosen empirically based on the behavior observed for the LyaCoLoRe mock0 validation sample:
the dominant failure mode in this regime is biased column-density regression,
with redshift localization already stable.

\subsection{Prediction workflow and catalog construction}
\label{subsec:pipeline}

After the training stage, the prediction workflow is available and can be used for DESI spectra or mocks equivalently. In this workflow, each quasar sightline is converted into sliding
windows, assigned to the appropriate $\SNRP$ bin, and evaluated with the
CNN trained for that bin.  Each CNN has its own learned
weights, stored in a separate checkpoint.  Window-level outputs are merged into a raw DLA catalog containing $Conf_{DLA}$, $\zDLA$, and raw
$\logNHI$. The updated implementation unifies the previously
separate prediction workflows for mock and observational spectra within a single package version.

The production code was also refactored to evaluate sightlines in GPU
batches while leaving the model and candidate-selection logic unchanged.
In benchmark production runs on Perlmutter at the National Energy
Research Scientific Computing Center (NERSC), the refactor reduces the
cost of processing a full DESI DR2 mock from approximately 100 CPU node-hours to a few
GPU node-hours, supporting repeated mock validation and catalog
production at DESI survey scale.

\subsection{Column-density calibration}
\label{subsec:afb}

The retrained CNN improves detection performance, but its raw
column-density output retains a residual S/N-dependent
bias~\textcolor{blue}{\citep{Y3.lya-s2.Brodzeller.2025}}. We therefore post-process the catalog by calibrating $\NHI$ for the
CNN-selected candidates.

\begin{figure}[htbp]
  \centering
  \includegraphics[width=0.8\textwidth]{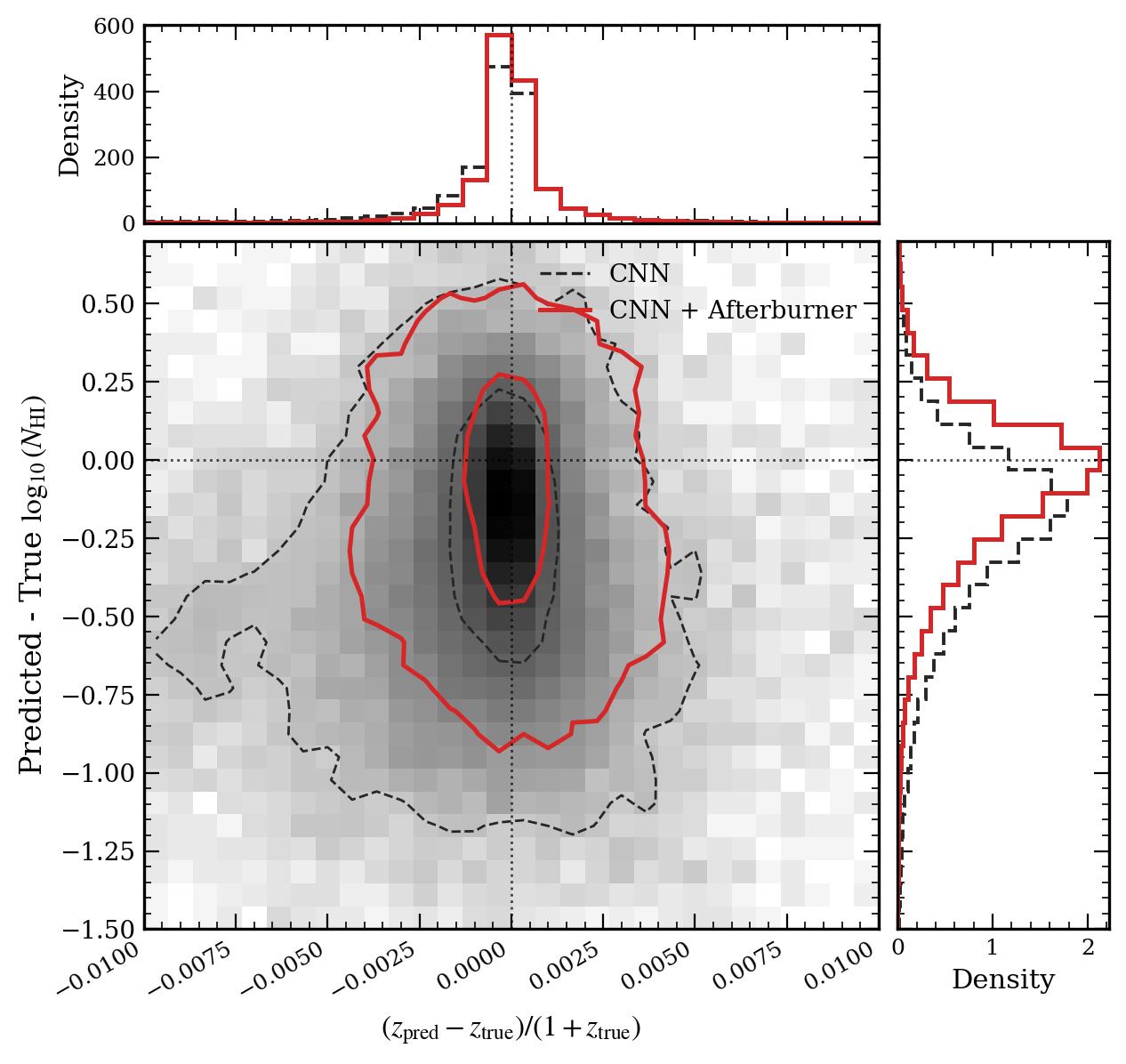}%
  \caption{Joint distribution of the absorber-redshift and
    column-density residuals for true-positive DLA detections with
    $\logNHI > 20.3$ in the LyaCoLoRe mock0 validation sample.  Black
    dashed contours and marginal distributions show the raw CNN output,
    while red solid contours and marginal distributions show the catalog
    after the column-density correction.}
  \label{fig:afterburner_bias}
\end{figure}

This calibration is carried out using XGBoost regressors~\citep{ChenGuestrin2016}, trained on the LyaCoLoRe mock0 CNN candidates matched to a truth DLA using the same redshift-matching criterion as the validation analysis. We train one regressor in each of the three $\SNRP$ bins, with 200 trees, maximum depth 4,
learning rate 0.05, subsampling fraction 0.9, and column-sampling
fraction 0.9. The features are the raw CNN $\logNHI$, $\zDLA$,
$\zQSO$, $\SNRP$, $Conf_{DLA}$, and the CNN
column-density uncertainty estimate; the truth $\logNHI$ is used for training. While the CNN jointly optimizes classification, absorber localization,
and column-density estimation, the afterburner adds a regression
dedicated to $\logNHI$ at the catalog stage.
This step is designed to calibrate residual biases in the CNN
column-density estimates; the learned correction remains dependent
on the mock DLA distribution. In the post-processed catalog, $Conf_{DLA}$, $\zDLA$, and the selected candidate
set are kept unchanged, while the reported column density is updated.
Figure~\ref{fig:afterburner_bias} illustrates the impact of this post-processing on the column density. 

\FloatBarrier

\section{Results}
\label{sec:performance}

We evaluate the updated CNN finder performance on the LyaCoLoRe mock0 validation sample ($20\%$ of the mock), and on the complete Saclay
mock0 sample, by applying the same quasar-redshift, Ly$\alpha$-forest
wavelength, and BAL-removal cuts as in the catalog construction.  In
this section, $\SNRR$ denotes the mean per-pixel S/N over
$1420<\lambda_{\rm RF,QSO}<1480$~\AA~\textcolor{blue}{\citep{Y3.lya-s2.Brodzeller.2025}}, as recorded in the DESI DR2 DLA catalog~\textcolor{blue}{\citep{Y3.lya-s2.Brodzeller.2025}}. This convention avoids biasing
the evaluation against sightlines whose Ly$\alpha$ forest S/N is lowered
by DLA absorption. A DLA candidate is counted as a true positive if it
matches a true DLA with
\begin{equation}
  \left|\frac{z_{\rm pred} - z_{\rm true}}{1+z_{\rm true}}\right|
  < 0.01 ,
  \label{eq:tp}
\end{equation}
following the matching tolerance used in~\textcolor{blue}{\citep{Y3.lya-s2.Brodzeller.2025}}.  Purity is the fraction of selected
finder candidates that satisfy eq.~(\ref{eq:tp}); completeness is
the fraction of truth DLAs recovered by the selected finder catalog.
Unless stated otherwise, both quantities are computed for
$\logNHI>20.3$ and are reported in bins of $\SNRR$ and $\logNHI$.

\subsection{Redshift and column density}
\label{subsec:nhi_calibration}

Based on the LyaCoLoRe mock0 DLA candidates that are matched to truth DLA, we find that the reconstructed DLA redshift bias is negligeable, with $\langle (z_{\rm pred}-z_{\rm true})/(1+z_{\rm true})\rangle
=-6.3\times10^{-5}$. The standard deviation of the residuals provides an estimate of the statistical uncertainty in the redshift of $1.5\times10^{-3}$.

As shown in Figure~\ref{fig:afterburner_bias}, the column-density calibration reduces the observed bias in the CNN estimate for $N_{\rm HI}$. Again based on matched LyaCoLoRe mock0 candidates, the $N_{\rm HI}$ residual improves from $\langle \logNHI_{\rm pred}-\logNHI_{\rm true}\rangle=-0.184$ dex for
the raw CNN catalog to $-0.097$ dex after the correction.
The corresponding scatter is nearly unchanged, varying from $0.24$ dex before the correction to
$0.25$ dex after the correction.  

For the same matched candidates, the mean residual becomes more negative
with increasing truth $\logNHI$, particularly at low $\SNRR$.
At $20.3\leq\logNHI_{\rm true}<20.4$ and
$21.6\leq\logNHI_{\rm true}<22.0$, the mean residuals change from
$-0.106$ and $-0.374$ dex before the correction to
$-0.056$ and $-0.232$ dex after the correction.
The mean bias remains negative near the DLA threshold, and the
scatter increases from $0.198$ to $0.250$ dex at
$20.3\leq\logNHI_{\rm true}<20.5$.

\subsection{Purity and completeness}
\label{subsec:comp_original}
\label{subsec:frontier}

\begin{figure}[htbp]
  \centering
  \includegraphics[width=\textwidth]{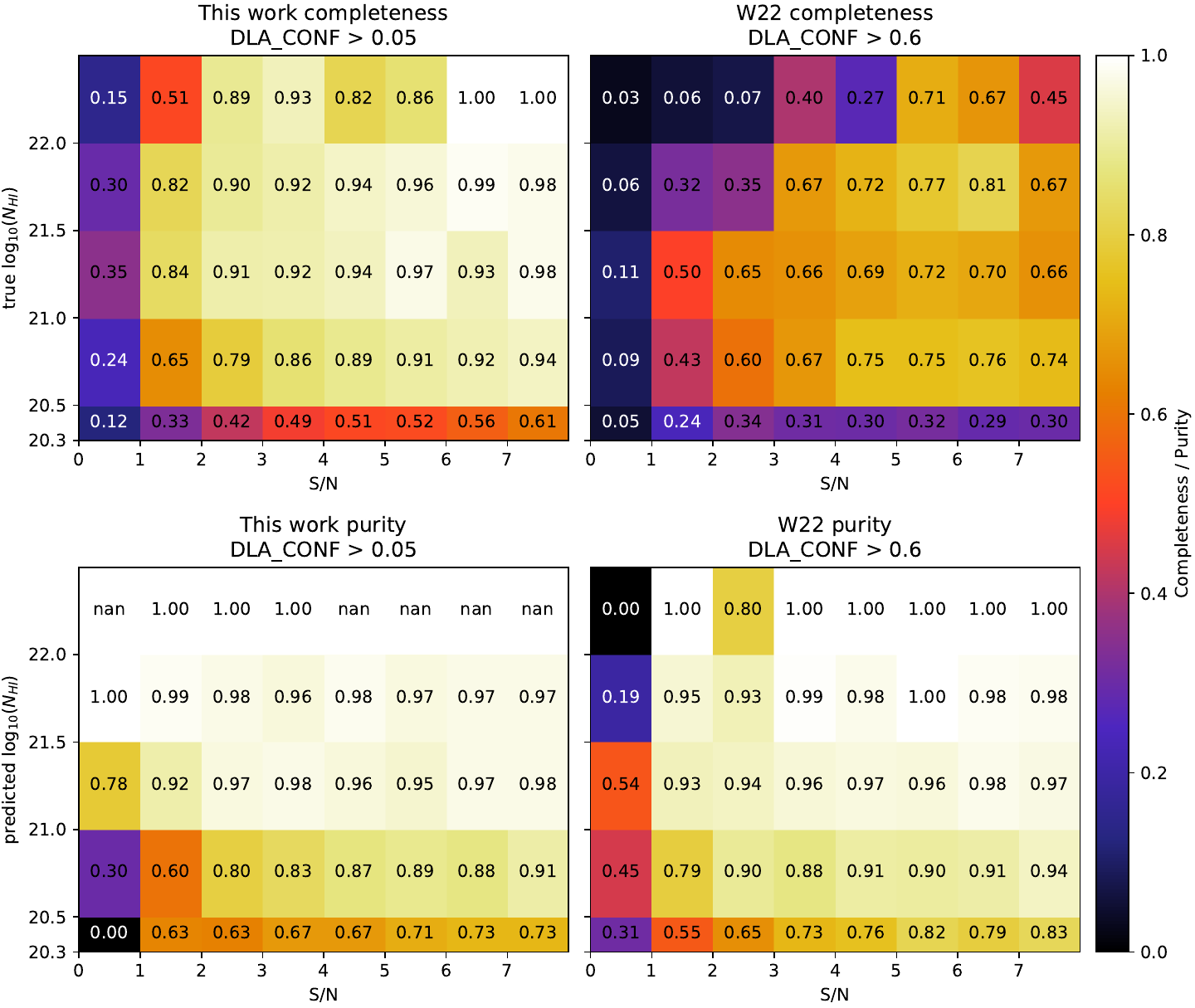}
  \caption{Completeness and purity matrices on the LyaCoLoRe mock0
    validation sample after BAL removal.  The panels compare the updated
    CNN with W22.  The
    completeness panels are binned by truth $\logNHI$; the purity
    panels are binned by predicted $\logNHI$.  The horizontal axis shows
    $\SNRR$ (catalog field \texttt{SNR\_REDSIDE}).
    Purity is undefined in bins without selected candidates.}
  \label{fig:comp_original}
\end{figure}

Based on the LyaCoLoRe mock0
validation sample, Figure~\ref{fig:comp_original} compares the performance in terms of purity/completeness matrices of our updated CNN catalog with the equivalent catalog based on the W22 finder. The matrices use the same $\SNRR$ definition and
column-density binning for both finders. Confidence cuts in this Figure were chosen in order to yield similar purity for the two finders: the updated catalog is shown at
$\CDLA>0.05$, while W22 is shown at $\CDLA>0.6$ (the CNN operating
point used in the DR2 Ly$\alpha$ BAO~\textcolor{blue}{\citep{Y3.lya-s2.Brodzeller.2025}}). The $C_{\rm DLA}$ confidence scale differs substantially between W22 and the updated CNN.

At similar purity, the updated catalog recovers more of the DLA population across the
central $\SNRR$ and column-density range used by the Ly$\alpha$ forest
analysis. For example, at $20.5<\logNHI<21.0$ and $3<\SNRR<4$, the
completeness increases from 0.67 for W22 to 0.86 for the updated catalog. At
$21.0<\logNHI<21.5$ and $2<\SNRR<3$, it increases from
0.65 to 0.91.  The near-threshold bin remains more difficult: at
$20.3<\logNHI<20.5$ and $3<\SNRR<4$, the corresponding values are 0.31
and 0.49. Note that purity and completeness in the lowest column-density bin,
$20.3<\logNHI<20.5$, are particularly sensitive to scatter across
the DLA threshold: sub-DLAs scattered above the threshold reduce
purity, while true DLAs scattered below it reduce completeness.

The purity matrices show the corresponding trade-off between retaining
additional candidates and controlling false positives. For the updated
catalog, at the working point $\CDLA>0.05$ chosen for Figure~\ref{fig:comp_original}, purity is at least 0.95 for predicted $21.0<\logNHI<21.5$ in all
$\SNRR>2$ bins. The lowest predicted column-density bin has lower
purity, with values of 0.67--0.73 for $\SNRR>3$.

\FloatBarrier

\begin{figure}[htbp]
  \centering
  \includegraphics[width=\textwidth]{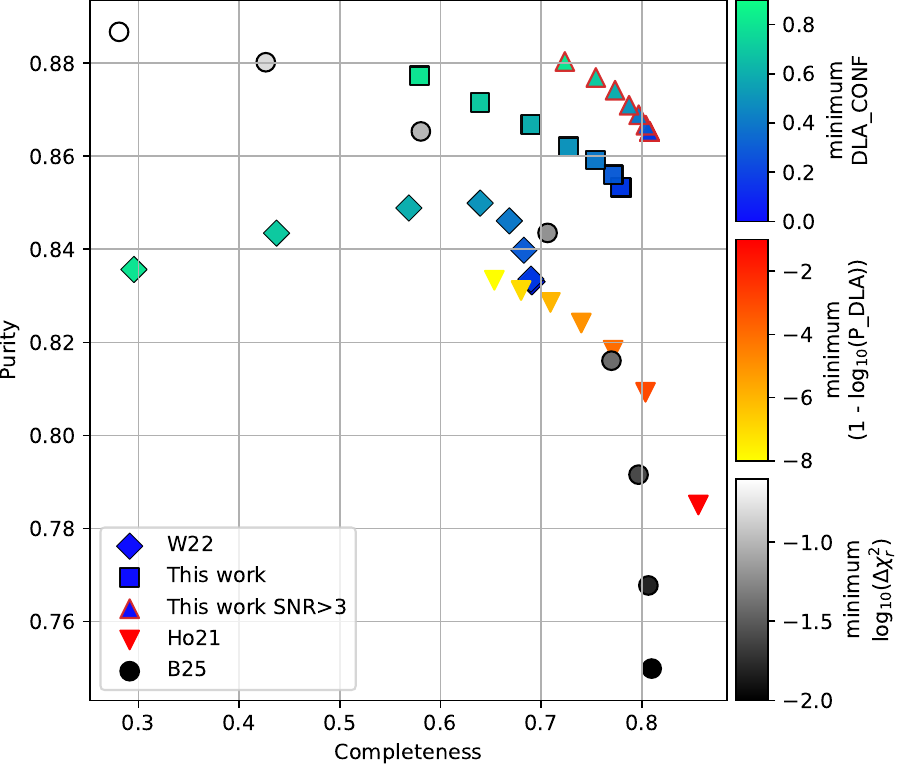}
  \caption{Purity versus completeness for W22, the updated CNN,
    Ho21, and B25, based on the LyaCoLoRe mock0 sample with
    $\SNRR>2$ and $\logNHI>20.3$.  Marker colors encode the selection
    threshold used for each method.}
  \label{fig:frontier}
\end{figure}

Figure~\ref{fig:frontier} extends this comparison by showing the purity--completeness behavior of different finders, obtained by scanning over each method's own selection statistics ($Conf_{DLA}$ for the CNNs,
$P_{\rm DLA}$ for Ho21, and $\Delta\chi_r^2$ for
B25). The curves are computed from the same LyaCoLoRe mock0 sample, for $\SNRR>2$ and $\logNHI>20.3$.

Our retrained CNN lies above W22 over the threshold range
shown, indicating an improvement in both purity and completeness.
It is therefore a useful component of a merged DESI
DLA catalog, in which its selections can be combined with Ho21 and
B25 to improve the overall purity--completeness balance.

\FloatBarrier

\subsection{Test on the Saclay mock}
\label{subsec:saclay_val}

\begin{figure}[htbp]
  \centering
  \includegraphics[width=\textwidth]{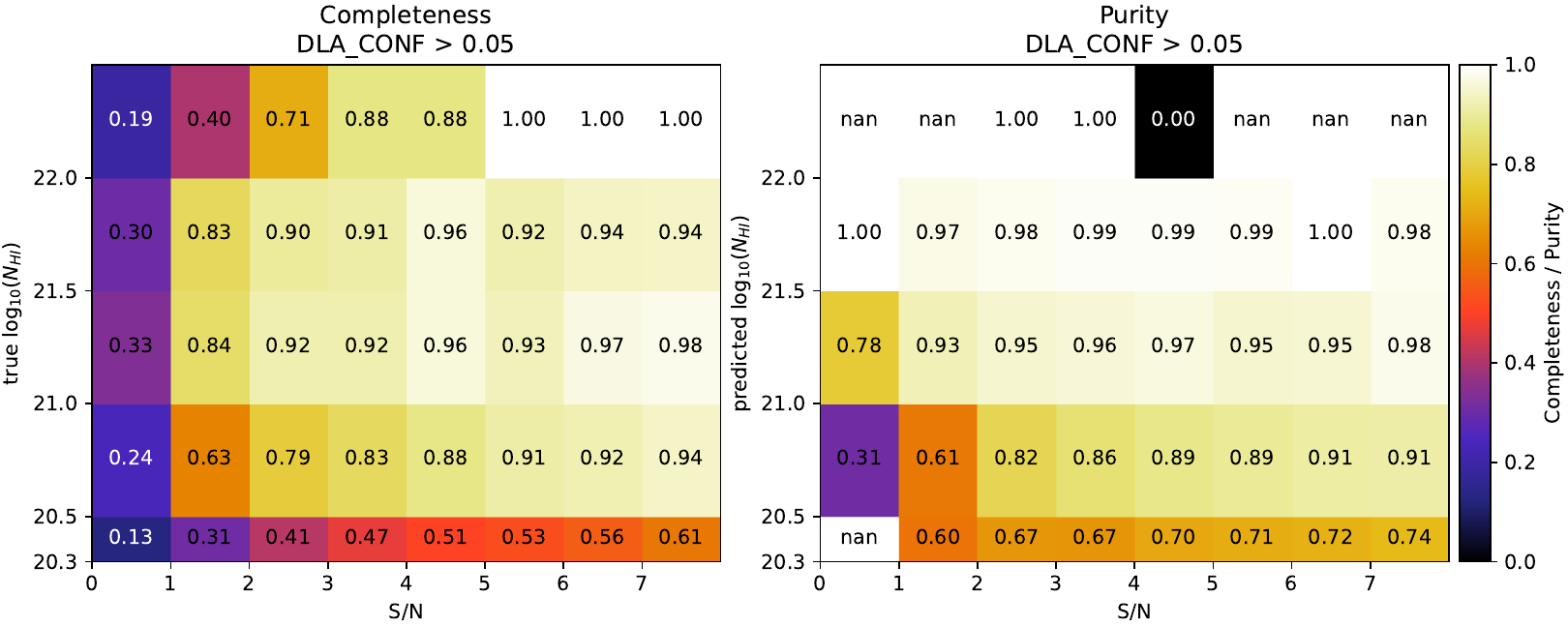}
  \caption{Completeness and purity matrices for the updated CNN on the
    Saclay mock0 validation sample at
    $\CDLA>0.05$.  Completeness is binned by truth
    $\logNHI$, and purity is binned by predicted $\logNHI$.  The
    horizontal axis shows $\SNRR$ (catalog field \texttt{SNR\_REDSIDE}).}
  \label{fig:saclay}
\end{figure}

The Saclay mock0 sample provides an independent validation set with a
different mock-generation prescription from the LyaCoLoRe mock0. The two realizations are statistically independent, though they
share the same model for S/N distribution and mean transmitted flux (as implemented in \texttt{desisim}).
Figure~\ref{fig:saclay} shows the Saclay completeness and purity
matrices at $\CDLA>0.05$.

The Saclay matrices reproduce the main behavior seen in the LyaCoLoRe mock0
validation: performance is strongest at higher S/N and higher column
density.  The most difficult region remains the low-S/N,
near-threshold part of the catalog.  For example, the completeness is
0.83 at $20.5<\logNHI<21.0$ and $3<\SNRR<4$, increasing to 0.91 at
$5<\SNRR<6$.  The corresponding near-threshold completeness at
$20.3<\logNHI<20.5$ is 0.47 and 0.53 in the same two $\SNRR$ bins. The CNN trained on the
LyaCoLoRe mock0 yields consistent purity and completeness on the independent
Saclay realization.

\FloatBarrier

\section{Application: the impact of DLA masking on $P_{\rm 1D}$}
\label{sec:p1d}

The performance of a DLA catalog impacts essentially all Ly$\alpha$ forest cosmological analyses, primarily through the mask applied to the transmitted-flux field. The most obvious effect is the presence of missed DLAs, which leave unmasked damping-wing absorption features in the forest. Conversely, false positives remove valid forest pixels in a manner correlated with the Ly$\alpha$ forest signal itself, thereby also biasing the measured Ly$\alpha$ correlations. In this Section, we focus on the impact of the DLA catalog on the one-dimensional Ly$\alpha$ power spectrum. We provide an updated DESI DR1 $P_{\rm 1D}$ measurement using this work's DLA finder, and we study how the change in DLA catalog impacts the cosmological interpretation.

We focus here on the DESI DR1 $P_{\rm 1D}$ measurement obtained through the FFT approach, in which the statistical estimator for $P_{\rm 1D}$ relies on averaging the Fourier transform of the Ly$\alpha$ forests from individual quasar lines-of-sight. We follow exactly the method described in \cite{ravoux2025desi}, including the fluctuation-field definition, continuum treatment, noise subtraction,
resolution correction, metal correction, and inverse-variance weighting. 
We adopt the FFT approach because its lower computational cost
relative to other $P_{\rm 1D}$ estimator \cite{karaccayli2025desi} facilitates repeated $P_{\rm 1D}$ measurements
on mocks with different DLA masks.
When fitting the measurement (section~\ref{subsec:p1d_fit}), we use the same emulator-based cosmological interpretation as described in~\cite{chaves2026cosmological}.

We consider three DLA catalogs and masks here:
\begin{itemize}
    \item \textbf{Updated CNN:} This mask is based on the new, calibrated catalog described in section~\ref{subsec:comp_original}, with confidence cut $\CDLA>0.05$ and column-density threshold $\logNHI>20.3$.
    \item \textbf{Original CNN+GP (W22+H021):} This DLA mask exactly matches the one used in the original $P_{\rm 1D}$ measurement in~\cite{ravoux2025desi}. It uses both W22 and Ho21 finders, with the following parameters: W22 detections require $\CDLA>0.2$ for mean quasar S/N above 3 and $\CDLA>0.3$ below 3.  Ho21 detections require $P_{\rm DLA}>0.9$.
    \item \textbf{Original CNN (W22):} This mask is the same as above but using only the W22 finder.
\cite{ravoux2025desi}).
\end{itemize}

In all cases, the masks use the column-density threshold $\logNHI>20.3$.
All measurements below use identical FFT settings and differ only in the DLA mask, so ratios of measured power spectra isolate the effect of the DLA catalog.

For compactness we define
\begin{equation}
  R_{a/b}(k,z) \equiv
  \frac{P_{\rm 1D}^{a}(k,z)}{P_{\rm 1D}^{b}(k,z)} ,
  \label{eq:p1d_ratio_def}
\end{equation}
where $a$ and $b$ denote two different DLA masks.

\subsection{Mock validation}
\label{subsec:p1d_mock}

We test the impact of DLA masking on simulated data, again using LyaCoLoRe mock0 described in section~\ref{subsec:mocks}. We compute $P_{\rm 1D}$ using four different DLA masks: the three above-mentioned masks, and the mask built from the truth DLA catalog, which is available for this mock sample. The truth mask removes all systems with $\log N_{\rm HI}>20.3$ and keeps all lower-column-density absorbers. The left column
of Figure~\ref{fig:p1d_mock} shows the three corresponding ratios
$R_{\mathrm{W22}/\mathrm{truth}}$,
$R_{\mathrm{W22+Ho21}/\mathrm{truth}}$, and
$R_{\mathrm{updated}/\mathrm{truth}}$.

Several effects can bias $P_{\rm 1D}$ relative to the truth mask.
(i) Strong DLAs ($\log N_{\rm HI}>21$) missed by the finder remain in the forest and add power at $k\lesssim0.2\,{\rm \AA}^{-1}$.
(ii) Because the predicted $N_{\rm HI}$ scatters around the $\log N_{\rm HI}=20.3$ threshold, some sub-DLAs get masked. This removes power up to $k\sim0.6\,{\rm \AA}^{-1}$.
(iii) Noise fluctuations and sub-DLAs are more likely to trigger a detection when they lie on top of large-scale overdensities. The mask then preferentially removes overdense regions of the forest, which suppresses power in the first few $k$ bins.

At low wavenumber, $k\lesssim0.25\,{\rm \AA}^{-1}$, the W22
mask gives $R_{\mathrm{W22}/\mathrm{truth}}$ in excess of unity by up to 5\%. This is consistent with under-masking (effect~i): some DLAs missed by
W22 remain in the forest and add large-scale absorption
power. Conversely, the W22+Ho21 mask yields
$R_{\mathrm{W22+Ho21}/\mathrm{truth}}$ below
unity, by up to 5\% at $k\lesssim0.25\,{\rm \AA}^{-1}$ and by $\sim1\%$ up to $k\sim0.6\,{\rm \AA}^{-1}$. We attribute the latter to the masking of sub-threshold systems (effect~ii), and the low-$k$ deficit to the preferential masking of overdense regions (effect~iii), since missed strong DLAs would act in the opposite direction. Finally, for the
updated-CNN mask we find that $R_{\mathrm{updated}/\mathrm{truth}}$ fluctuates around unity by at most 2.5\% over the same range.

We checked with the truth catalog whether the updated CNN misses more strong DLAs than W22+Ho21. If it did, effect (i) could compensate effect (iii). For true DLAs with $\log N_{\rm HI}>21$ in the spectra used for $P_{\rm 1D}$ (SNR$\,>1$, $z>2.1$), both finders recover 96\% of the systems. Both rates drop to 93\% when the finder's estimate must also satisfy $\log N_{\rm HI}>20.8$. The updated CNN also has fewer strong DLAs whose $N_{\rm HI}$ is badly underestimated. Missed strong DLAs therefore cannot explain the difference between the two masks at $k\lesssim0.2\,{\rm \AA}^{-1}$. The remaining explanation is a weaker effect (iii): the updated CNN appears less prone to triggering on overdense regions and sub-threshold absorbers. This is an indication rather than a proof.

We conclude that, for this specific mock (in particular, with specific
noise properties and a given, standard HCD model), the updated CNN finder yields a nearly unbiased
$P_{\rm 1D}$ relative to the truth-mask result over these scales.

\subsection{DESI DR1 data measurement}
\label{subsec:p1d_dr1}

\begin{figure}[htbp]
\centering
\includegraphics[width=\textwidth]{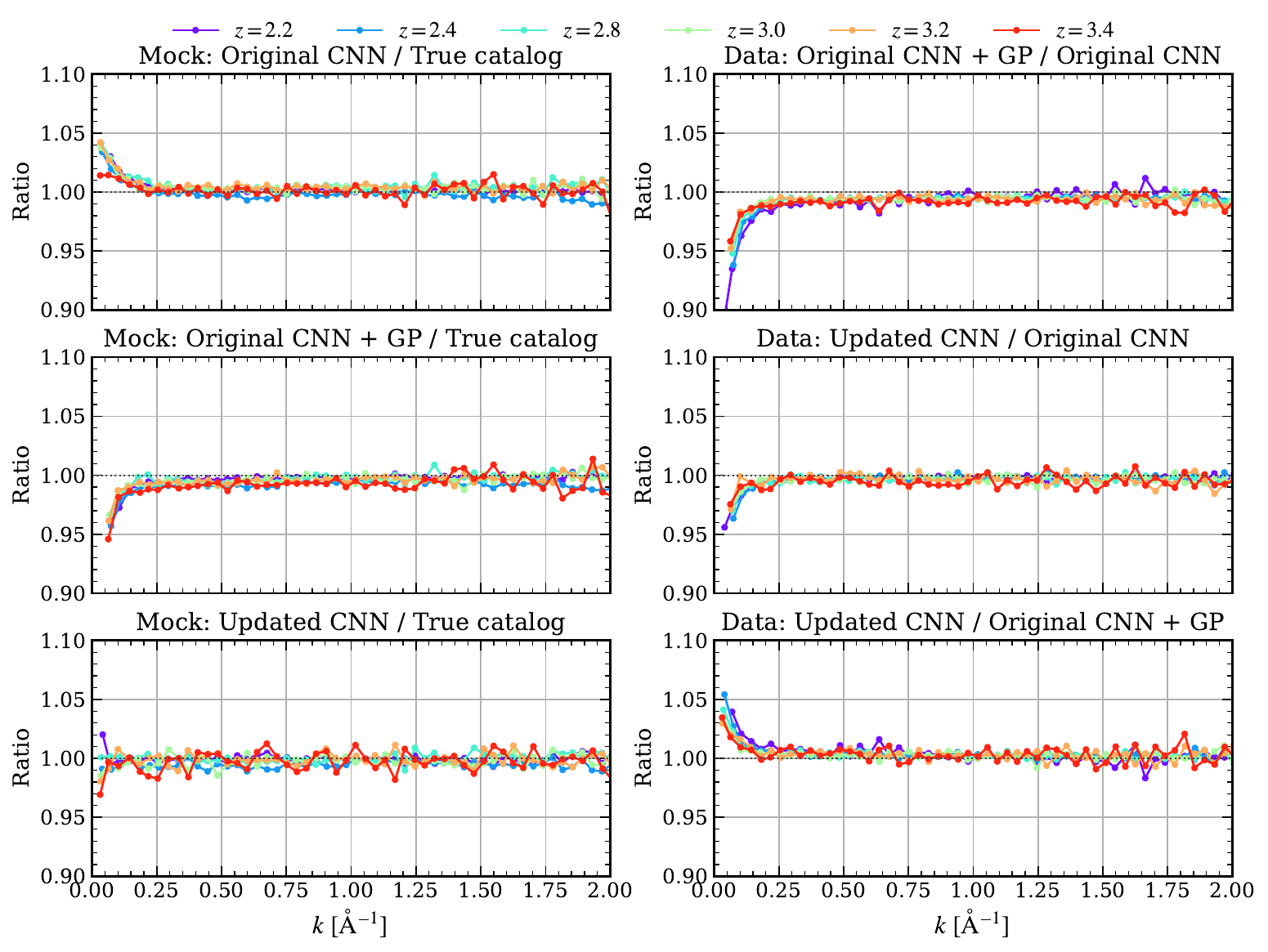}
\caption{Impact of DLA masking on the one-dimensional Ly$\alpha$
  forest power spectrum.  All panels show ratios of FFT
  $P_{\rm 1D}$ measurements.  Left: LyaCoLoRe mock0 ratios relative to
  the truth DLA mask.  From top to bottom the panels show the
  W22 mask, the W22+Ho21 mask, and the updated-CNN
  mask relative to the truth DLA mask.  Right: DESI DR1 measurement ratios.
  From top to bottom the panels show W22+Ho21 relative to
  W22, the updated-CNN mask relative to W22, and the updated-CNN
  mask relative to W22+Ho21.  The FFT measurement follows
  \cite{ravoux2025desi}.}
\label{fig:p1d_mock}
\end{figure}

For DESI DR1 data, we compute $P_{\rm 1D}$ using the three above-mentioned masks. The right column of Figure~\ref{fig:p1d_mock} shows
ratios among these masks:
$R_{\mathrm{W22+Ho21}/\mathrm{W22}}$,
$R_{\mathrm{updated}/\mathrm{W22}}$, and
$R_{\mathrm{updated}/\mathrm{W22+Ho21}}$.

The DLA catalogs supplied to the DR1 $P_{\rm 1D}$
masking pipeline contain 67,116, 122,458, and 77,841 candidates for
W22, W22+Ho21, and the updated CNN, respectively.
The DR1 measurement ratios are consistent with the patterns found in the mock.
Adding Ho21 to W22 lowers the measured power,
$R_{\mathrm{W22+Ho21}/\mathrm{W22}}<1$, consistent with the mock indication
that the W22+Ho21 mask over-masks relative to the truth DLA mask.
The updated-CNN mask also yields lower power than W22,
$R_{\mathrm{updated}/\mathrm{W22}}<1$,
consistent with the updated finder masking DLA absorption missed by
W22.  Finally, $R_{\mathrm{updated}/\mathrm{W22+Ho21}}>1$ at $k\lesssim0.2\,{\rm \AA}^{-1}$, with a marginal (sub-percent) excess extending up to $k\sim0.6\,{\rm \AA}^{-1}$. This indicates
that the updated-CNN mask has a smaller masking footprint than the
W22+Ho21 mask, again matching the mock interpretation that W22+Ho21 is
the most aggressive masking choice.

\FloatBarrier

\subsection{Cosmological fit with the updated DLA catalog}
\label{subsec:p1d_fit}

The ratio measurements above quantify the direct response of the measured
$P_{\rm 1D}$ to the DLA mask.  We now propagate this updated measurement
through the emulator-based DESI DR1 Ly$\alpha$ forest likelihood to
evaluate whether the catalog replacement shifts cosmological inference.
We use the emulator framework of \cite{chaves2026cosmological}, which
predicts the Ly$\alpha$ forest flux power spectrum from hydrodynamical
simulations and includes nuisance parameters for the mean transmitted
flux, thermal state, pressure smoothing, metals, HCD contamination, and
spectrograph resolution.

\begin{figure}[htbp]
\centering
\includegraphics[width=0.75\textwidth]{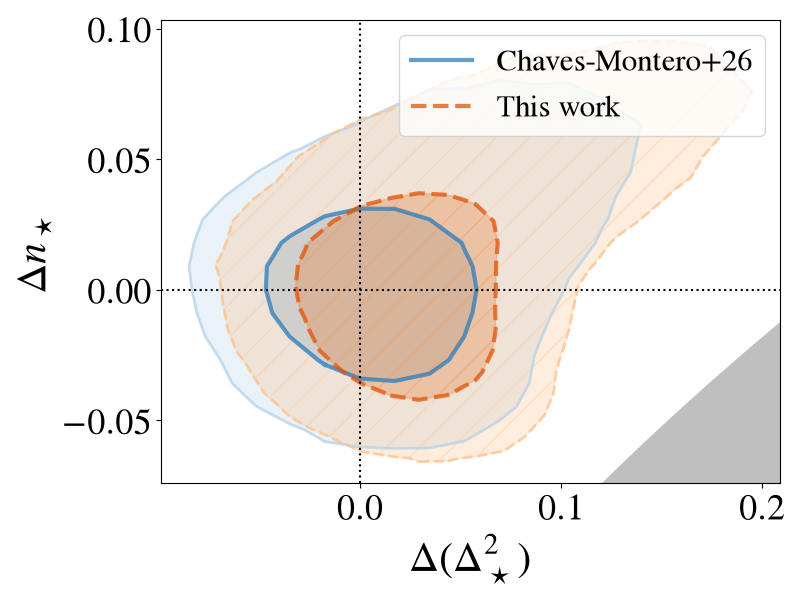}
\caption{
Posterior constraints on the compressed cosmological parameters
$\Delta_\star^2$ and $n_\star$.  The blue contours show the fit from \cite{chaves2026cosmological}, which is based on the
DESI DR1 FFT $P_{\rm 1D}$ measurement of \cite{ravoux2025desi}.  The
orange contours show the fit obtained using the updated catalog.  Inner
and outer contours correspond to the 68\% and 95\% credible regions.}
\label{fig:p1d_cosmology_compare}
\end{figure}

We perform two fits with identical likelihood assumptions and covariance
matrices.  The baseline fit follows the DESI DR1 $P_{\rm 1D}$
cosmological analysis of \cite{chaves2026cosmological}, applied to the
published DESI DR1 FFT $P_{\rm 1D}$ measurement of
\cite{ravoux2025desi}.  The second fit uses the same framework with the
updated DLA catalog introduced in this work.  Figure~\ref{fig:p1d_cosmology_compare} compares
the compressed cosmological parameters $\Delta_\star^2$ and $n_\star$,
which describe the amplitude and logarithmic slope of the linear matter
power spectrum at the pivot scale used in the DESI DR1 analysis. The
68\% and 95\% credible regions of the two posterior distributions
overlap substantially. Therefore, the cosmological results of~\cite{chaves2026cosmological} are not significantly impacted by variations in the DLA catalog such as those considered in this work.

\begin{figure}[htbp]
\centering
\includegraphics[width=\textwidth]{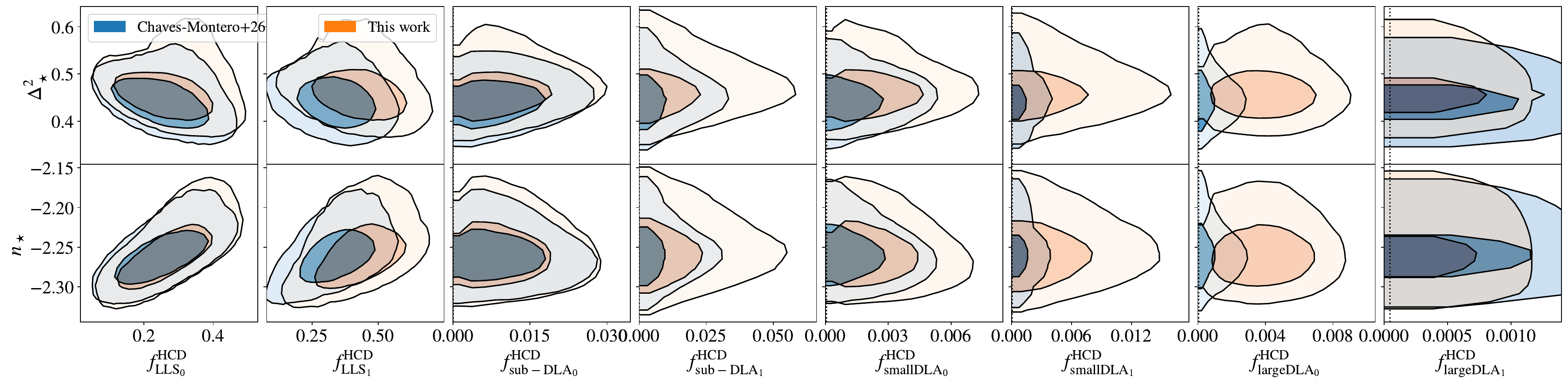}
\caption{
Comparison of posterior constraints from the two $P_{\rm 1D}$ measurements considered in this work, on the parameters describing high-column-density
systems. The panels show the constraints for Lyman-limit systems,
sub-DLAs, small DLAs, and large DLAs.
}
\label{fig:p1d_hcd_parameters}
\end{figure}

This conclusion does not apply to HCD-related nuisance parameters in the same cosmological fit. These parameters are used as a multiplicative correction to the model power spectrum, of the form~\cite{chaves2026cosmological}

\begin{equation}
    C_{\rm HCD}(k,z) = 1 + \sum f_i^{\rm HCD}(z)\left[a_i(z) e^{b_i(z) k} -1\right]
\end{equation}

\noindent where $i$ indexes the different HCD model categories labelled LLS, sub-DLA, small-DLA and large-DLA, which correspond to increasing column densities. The coefficients $a_i(z)$ and $b_i(z)$ are provided in Table 3 of~\cite{chaves2026cosmological} and kept fixed, with a power-law redshift dependence. The $f_i(z)$ are the varying parameters of the model. For each HCD category, as in~\cite{chaves2026cosmological} their redshift dependence is a linear interpolation using redshift nodes at $z=2.2$ and $z=4.2$.
The nuisance parameters associated with LLS and sub-DLAs (i.e. relatively low-column density absorbers) remain statistically compatible between the baseline and updated-catalog fits, as shown in
Figure~\ref{fig:p1d_hcd_parameters}.  Conversely, the fit with the updated catalog prefers a larger HCD contribution. The increase is most significant for large DLAs at the low-redshift node and marginal for small DLAs and high-redshift sub-DLAs. This pattern follows the scale dependence of $R_{\mathrm{updated}/\mathrm{W22+Ho21}}$. The large-DLA, small-DLA and sub-DLA corrections act up to $k\sim0.2$, $0.3$ and $0.6\,{\rm \AA}^{-1}$, respectively. $R_{\mathrm{updated}/\mathrm{W22+Ho21}}$ exceeds unity clearly at the lowest of these scales and only marginally at the others. This
is expected, since the updated-catalog mask has a smaller
masking footprint, so a larger fraction of the remaining high-column-density
absorption is left to the likelihood's parametric HCD contamination
model.  Table~\ref{tab:selected_fit_parameters} summarizes the HCD
amplitudes most directly connected to absorber masking, together with the
spectrograph-resolution nuisance parameter that shows the largest visible
central shift in the full fit table. The complete list of nuisance
parameters is given in appendix~\ref{app:complete_fit_results}.

\begin{table}[htbp]
\centering
\caption{Selected fit parameters from the baseline fit and the
fit using the updated DLA catalog.  The rows shown are the
HCD amplitudes most directly related to absorber masking, plus the
spectrograph-resolution nuisance parameter showing the largest shift in
its central value. The subscripts 0 and 1 label contamination amplitudes at the redshift nodes $z=2.2$ and $z=4.2$, respectively.}
\label{tab:selected_fit_parameters}
\small
\begin{tabular}{lcc}
\hline
Parameter & Baseline fit & Updated DLA catalog \\
\hline
$f^\mathrm{HCD}_{{\rm sub-DLA}_1}$ &
$0.0032^{+0.0071}_{-0.0024}$ &
$0.0085^{+0.0142}_{-0.0059}$ \\
$f^\mathrm{HCD}_{{\rm small DLA}_1}$ &
$2.69^{+7.39}_{-1.83}\times10^{-4}$ &
$0.0031^{+0.0040}_{-0.0021}$ \\
$f^\mathrm{HCD}_{{\rm large DLA}_0}$ &
$3.15^{+7.05}_{-2.17}\times10^{-4}$ &
$0.0039^{+0.0020}_{-0.0018}$ \\
$f^\mathrm{HCD}_{{\rm large DLA}_1}$ & $1.81^{+4.52}_{-1.11}\times10^{-4}$ & $1.12^{+1.91}_{-0.53}\times10^{-4}$ \\
\hline
\end{tabular}
\end{table}

In summary, the $P_{\rm 1D}$ ratio measurements and likelihood fits show that our updated DLA mask reduces the biases seen in mocks for the W22 and W22+Ho21 masks. The cosmological information content of the
DESI DR1 $P_{\rm 1D}$ measurement nevertheless appears robust to this change.

\section{Discussion and conclusions}
\label{sec:discussion}

We have presented an updated version of the CNN DLA finder adapted to the DESI Ly$\alpha$ forest analyses. The update keeps the CNN
architecture of the previous DESI implementation, but three components of the pipeline are changed: the model is retrained on a recent LyaCoLoRe mock using three different signal-to-noise subsamples, the prediction code is refactored into a
unified GPU-accelerated workflow, and a post-processing calibration model reduces the bias in the reported DLA column densities.

The retrained model improves the purity--completeness performance of
the CNN relative to its original DESI implementation. We checked this performance is consistent when using a different simulated sample, the Saclay mock0. The post-processing calibration
reduces the residual underestimation of $\NHI$ for CNN-selected
candidates.

This updated algorithm will be used to build a combined DESI DLA catalog based on DR2 data. In this work, we have also tested the impact of the updated catalog on a Ly$\alpha$ forest measurement that is known to be particularly sensitive to DLA masking: the one-dimensional Ly$\alpha$ forest power spectrum.  In LyaCoLoRe mock0,
the $P_{\rm 1D}$ measurement obtained with the updated-CNN mask agrees
with that obtained with the truth DLA mask at the 2.5\% level over
the scales most affected by DLA masking. This suggests that our updated DLA mask provides a less biases $P_{\rm 1D}$ measurement than those obtained with the W22 or W22+GP masks. Importantly, when fitting the DESI DR1 data with the model implemented in~\cite{chaves2026cosmological}, we find that the inferred DLA-related nuisance parameters are modified accordingly, but the cosmological parameters are not significantly changed.

The main remaining limitations of this updated finder arise from the incompleteness of the
CNN-selected sample, particularly at low S/N and near the DLA
column-density threshold.  The calibration model corrects column densities
for detected candidates, but recovering additional absorbers requires
improvements to the CNN detection stage itself.
These results support the use of the updated CNN finder as an improved CNN component of the DESI multi-finder DLA catalog strategy, in combination
with Ho21 and B25.

\section*{Data Availability}
The upgraded CNN DLA finder package in this work in publicly available at: desi-dlas \footnote{https://github.com/cosmodesi/desi-dlas/tree/main-unified-lowsnr}.
The machine-readable data underlying the figures in this paper
are available on Zenodo at \url{https://doi.org/10.5281/zenodo.23420017}.

\section*{Acknowledgements}

This research was funded in part by the French National Research Agency (ANR) as part of the project \url{https://anr.fr/Projet-ANR-22-CE92-0037}.

This material is based upon work supported by the U.S. Department of Energy (DOE), Office of Science, Office of High-Energy Physics, under Contract No. DE–AC02–05CH11231, and by the National Energy Research Scientific Computing Center, a DOE Office of Science User Facility under the same contract. Additional support for DESI was provided by the U.S. National Science Foundation (NSF), Division of Astronomical Sciences under Contract No. AST-0950945 to the NSF’s National Optical-Infrared Astronomy Research Laboratory; the Science and Technology Facilities Council of the United Kingdom; the Gordon and Betty Moore Foundation; the Heising-Simons Foundation; the French Alternative Energies and Atomic Energy Commission (CEA); the Secretariat of Science, Humanities, Technology and Innovation (SECIHTI) of Mexico; the Ministry of Science, Innovation and Universities of Spain (MICIU/AEI/10.13039/501100011033), and by the DESI Member Institutions: \url{https://www.desi.lbl.gov/collaborating-institutions}. Any opinions, findings, and conclusions or recommendations expressed in this material are those of the author(s) and do not necessarily reflect the views of the U. S. National Science Foundation, the U. S. Department of Energy, or any of the listed funding agencies.

The authors are honored to be permitted to conduct scientific research on I'oligam Du'ag (Kitt Peak), a mountain with particular significance to the Tohono O’odham Nation.

This work makes use of NumPy~\citep{van2011numpy} and
SciPy~\citep{virtanen2020scipy} for numerical computations,
Astropy~\citep{astropy2013astropy} for FITS and catalog handling, and
Matplotlib~\citep{hunter2007matplotlib} for visualization.
The CNN is implemented in TensorFlow~\citep{abadi2016tensorflow},
and the column-density calibration uses
XGBoost~\citep{ChenGuestrin2016}, with
scikit-learn~\citep{pedregosa2011scikit} for data splitting
and regression metrics.

\appendix
\section{Complete fit results}
\label{app:complete_fit_results}

This appendix lists the full set of nuisance-parameter constraints for
the baseline $P_{\rm 1D}$ fit and for the fit using the updated
DLA catalog in Table~\ref{tab:nuisance_comparison_complete}.

\begin{table*}
\centering
\caption{Comparison of nuisance-parameter constraints between the
baseline fit and the fit using the updated DLA catalog.}
\label{tab:nuisance_comparison_complete}
\begin{tabular}{lcc}
\hline
Parameter & Baseline fit & Updated DLA catalog \\
\hline
$f_{{\mathrm{Ly}\alpha-\mathrm{SiIII}}_0}$ & $8.59^{+0.56}_{-0.53}\times10^{-3}$ & $8.75^{+0.56}_{-0.54}\times10^{-3}$ \\
$f_{{\mathrm{Ly}\alpha-\mathrm{SiIII}}_1}$ & $0.0127^{+0.0026}_{-0.0022}$ & $0.0135^{+0.0027}_{-0.0023}$ \\
$k_{{\mathrm{Ly}\alpha-\mathrm{SiIII}}_0}$ & $8.37^{+0.87}_{-0.74}\times10^{-3}$ & $8.41^{+0.78}_{-0.67}\times10^{-3}$ \\
$k_{{\mathrm{Ly}\alpha-\mathrm{SiIII}}_1}$ & $0.0088^{+0.0030}_{-0.0022}$ & $0.0077^{+0.0022}_{-0.0017}$ \\
$f_{{\mathrm{Ly}\alpha-\mathrm{SiII}}_0}$ & $0.0127^{+0.0034}_{-0.0028}$ & $0.0109^{+0.0031}_{-0.0025}$ \\
$f_{{\mathrm{Ly}\alpha-\mathrm{SiII}}_1}$ & $3.09^{+1.03}_{-0.46}\times10^{-3}$ & $3.32^{+1.34}_{-0.63}\times10^{-3}$ \\
$k_{{\mathrm{Ly}\alpha-\mathrm{SiII}}_0}$ & $1.85^{+0.67}_{-0.51}\times10^{-3}$ & $2.60^{+0.93}_{-0.81}\times10^{-3}$ \\
$k_{{\mathrm{Ly}\alpha-\mathrm{SiII}}_1}$ & $0.0083^{+0.0078}_{-0.0042}$ & $0.0093^{+0.0096}_{-0.0049}$ \\
$f_{{\mathrm{SiII}-\mathrm{SiII}}_0}$ & $1.31^{+0.12}_{-0.12}$ & $1.40^{+0.11}_{-0.11}$ \\
$f_{{\mathrm{SiII}-\mathrm{SiII}}_1}$ & $2.09^{+0.90}_{-0.72}$ & $1.62^{+0.73}_{-0.56}$ \\
$k_{{\mathrm{SiII}-\mathrm{SiII}}_0}$ & $0.0121^{+0.0019}_{-0.0016}$ & $0.0126^{+0.0017}_{-0.0014}$ \\
$k_{{\mathrm{SiII}-\mathrm{SiII}}_1}$ & $0.0046^{+0.0022}_{-0.0017}$ & $0.0058^{+0.0029}_{-0.0021}$ \\
$r_{{\mathrm{SiIIa}}_0}$ & $1.46^{+0.47}_{-0.38}$ & $1.32^{+0.38}_{-0.32}$ \\
$r_{{\mathrm{SiIIa}}_1}$ & $0.56^{+0.33}_{-0.15}$ & $0.53^{+0.28}_{-0.12}$ \\
$r_{{\mathrm{SiII}-\mathrm{SiIII}}_0}$ & $3.52^{+1.11}_{-0.88}$ & $3.9^{+1.3}_{-1.0}$ \\
$r_{{\mathrm{SiII}-\mathrm{SiIII}}_1}$ & $44^{+34}_{-21}$ & $73^{+41}_{-33}$ \\
$f^\mathrm{HCD}_{{\rm LLS}_0}$ & $0.256^{+0.083}_{-0.083}$ & $0.269^{+0.089}_{-0.085}$ \\
$f^\mathrm{HCD}_{{\rm LLS}_1}$ & $0.345^{+0.087}_{-0.094}$ & $0.43^{+0.10}_{-0.11}$ \\
$f^\mathrm{HCD}_{{\rm sub-DLA}_0}$ & $0.0081^{+0.0074}_{-0.0050}$ & $0.0085^{+0.0077}_{-0.0051}$ \\
$f^\mathrm{HCD}_{{\rm sub-DLA}_1}$ & $0.0032^{+0.0071}_{-0.0024}$ & $0.0085^{+0.0142}_{-0.0059}$ \\
$f^\mathrm{HCD}_{{\rm small DLA}_0}$ & $1.06^{+1.47}_{-0.72}\times10^{-3}$ & $0.0020^{+0.0018}_{-0.0012}$ \\
$f^\mathrm{HCD}_{{\rm small DLA}_1}$ & $2.69^{+7.39}_{-1.83}\times10^{-4}$ & $0.0031^{+0.0040}_{-0.0021}$ \\
$f^\mathrm{HCD}_{{\rm large DLA}_0}$ & $3.15^{+7.05}_{-2.17}\times10^{-4}$ & $0.0039^{+0.0020}_{-0.0018}$ \\
$f^\mathrm{HCD}_{{\rm large DLA}_1}$ & $1.81^{+4.52}_{-1.11}\times10^{-4}$ & $1.12^{+1.91}_{-0.53}\times10^{-4}$ \\
$f_\mathrm{res_{0}}$ & $-0.041^{+0.016}_{-0.016}$ & $-0.023^{+0.015}_{-0.016}$ \\
$f_\mathrm{res_{1}}$ & $-0.019^{+0.016}_{-0.016}$ & $0.002^{+0.016}_{-0.016}$ \\
$f_\mathrm{res_{2}}$ & $-0.032^{+0.016}_{-0.016}$ & $-0.014^{+0.016}_{-0.016}$ \\
$f_\mathrm{res_{3}}$ & $-0.006^{+0.018}_{-0.018}$ & $-0.003^{+0.017}_{-0.017}$ \\
$f_\mathrm{res_{4}}$ & $-0.022^{+0.017}_{-0.017}$ & $-0.014^{+0.017}_{-0.017}$ \\
$f_\mathrm{res_{5}}$ & $-0.008^{+0.017}_{-0.017}$ & $-0.004^{+0.017}_{-0.017}$ \\
$f_\mathrm{res_{6}}$ & $-0.004^{+0.018}_{-0.018}$ & $-0.002^{+0.017}_{-0.018}$ \\
$f_\mathrm{res_{7}}$ & $0.000^{+0.017}_{-0.017}$ & $0.007^{+0.017}_{-0.017}$ \\
$f_\mathrm{res_{8}}$ & $-0.024^{+0.015}_{-0.015}$ & $0.070^{+0.015}_{-0.016}$ \\
$f_\mathrm{res_{9}}$ & $-0.020^{+0.016}_{-0.015}$ & $-0.018^{+0.016}_{-0.016}$ \\
$f_\mathrm{res_{10}}$ & $-0.051^{+0.017}_{-0.017}$ & $-0.059^{+0.017}_{-0.017}$ \\
\hline
\end{tabular}
\end{table*}

\bibliographystyle{JHEP}
\bibliography{refs}

\end{document}